\documentclass[aps,prd,reprint,superscriptaddress,nofootinbib,nolongbibliography,floatfix]{revtex4-2}
\ifdefined\XeTeXversion
  \usepackage[T1]{fontenc}
\fi
\usepackage{amsmath,amssymb,graphicx,booktabs,color}
\usepackage[colorlinks=true,linkcolor=blue,citecolor=blue,urlcolor=blue]{hyperref}
\graphicspath{{figures/}}
\newcommand{\dd}{\mathrm{d}}
\newcommand{\sgn}{\operatorname{sgn}}
\renewcommand{\Re}{\operatorname{Re}}
\newcommand{\mlow}{m_{\mathrm{low}}}
\newcommand{\ACP}{A_{\mathrm{CP}}}

\newcommand{\FF}{\mathrm{FF}}
\newcommand{\GeV}{\mathrm{GeV}}
\IfFileExists{orcidlink.sty}{\usepackage{orcidlink}}{}
\ifdefined\orcidlink\else
  \definecolor{orcidgreen}{RGB}{166,206,57}
  \DeclareRobustCommand{\orcidlink}[1]{%
    \href{https://orcid.org/#1}{\begingroup
      \setlength{\unitlength}{1pt}%
      \begin{picture}(7,7)
        \put(3.5,3.4){\makebox(0,0){\color{orcidgreen}\resizebox{7pt}{!}{$\bullet$}}}
        \put(3.5,3.3){\makebox(0,0){\color{white}\resizebox{4.7pt}{!}{\normalfont iD}}}
      \end{picture}\endgroup}}
\fi
\begin{document}
\title{Extracting partial-wave interference from angular asymmetries in
\texorpdfstring{$B^\pm\to K^\pm K^+K^-$}{B+- to K+- K+ K-}}

\author{Yi-Fan Zhao}
\affiliation{Physics Department, Ningbo University, Zhejiang 315211, China}
\author{Jing-Juan Qi\orcidlink{0000-0002-9260-9408}}
\email{jjqi@mail.bnu.edu.cn}
\affiliation{College of Information and Intelligence Engineering, Zhejiang Wanli University, Zhejiang 315101, China}
\affiliation{Physics Department, Ningbo University, Zhejiang 315211, China}
\author{Bang-Ming Gu}
\affiliation{College of Information and Intelligence Engineering, Zhejiang Wanli University, Zhejiang 315101, China}
\author{Zhen-Yang Wang\orcidlink{0000-0002-4074-7892}}
\email[Corresponding author: ]{wangzhenyang@nbu.edu.cn}
\affiliation{Physics Department, Ningbo University, Zhejiang 315211, China}
\author{Xin-Heng Guo\orcidlink{0000-0002-9309-9112}}
\email[Corresponding author: ]{xhguo@bnu.edu.cn}
\affiliation{School of Physics Science and Technology, Kunming University, Kunming 650214, China}

\begin{abstract}
Sizable localized $CP$ violation has been observed in charmless
three-body $B$ decays. However, integration over the full
helicity-angle range eliminates interference between distinct
partial waves owing to their orthogonality. To retain and
disentangle these interference contributions, we construct
angular asymmetry observables based on the zeros of Legendre
polynomials. Within the $S/P/D$ truncation, the first- and
third-order asymmetries jointly determine the real parts of
the $S$--$P$ and $P$--$D$ interference products, whereas
extracting the $S$--$D$ interference term requires the
$P$-wave fit fraction in addition to the second- and
fourth-order asymmetries. From separate fits to the
$B^+$ and $B^-$ hemisphere yields reported by LHCb for
$B^\pm\to K^\pm K^+K^-$, we find that the $S$--$P$ and
$P$--$D$ interference contributions to the integrated
angular asymmetries in $B^+$ decays nearly cancel at first
order but reinforce each other at third order.
Furthermore, $S$--$D$ interference plays a dominant role
in the integrated second-order $CP$ asymmetry.
This method provides a new approach to the experimental
study of partial-wave interference and the associated
$CP$ violation in other three-body decays.
\end{abstract}
\maketitle

\section{Introduction}
\label{sec:intro}
In charmless three-body $B$ decays, interference between
amplitudes with different strong and weak phases can generate
sizable local $CP$ asymmetries \cite{Chen:2021ftn,Klein2017,Zhang2013SP}.
For three pseudoscalars in the final state, interference
between distinct partial waves can contribute to the $CP$
rate difference with opposite signs in different angular
regions. At fixed two-body invariant mass, orthogonality
removes this contribution upon integration over the full
helicity-angle range. By resolving the angular dependence
of the $\pi^+\pi^-$ system, LHCb observed $CP$ violation
in $S$--$P$ interference in $B^\pm\to\pi^\pm\pi^+\pi^-$
\cite{LHCb2020Pions,LHCb2020PionAmp} and found evidence
for it in $S$--$D$ interference in
$B^\pm\to K^\pm\pi^+\pi^-$~\cite{LHCb2026Kpipi}.

In $B^\pm\to K^\pm K^+K^-$, scalar, vector, and tensor
amplitudes can overlap near the $K^+K^-$ enhancement at
$1.5\,\GeV$ \cite{Belle:2004drb,BaBar:2006hyf}. BABAR
improved the description of the angular moments by replacing
a broad scalar $f_X(1500)$ with $f_0(1500)$ and $f_2'(1525)$
and revising the nonresonant amplitude \cite{BaBar:2012iuj}.
The Dalitz plot of $B^\pm\to\pi^\pm K^+K^-$ shows destructive
interference between the $\rho^0(1450)$ and $f_2(1270)$
amplitudes~\cite{LHCb2019PiKK}. A perturbative QCD (PQCD)
analysis constrained by these data proposed a $\rho^0(1450)$
interpretation of the three-kaon enhancement~\cite{Zou2021FX}.
In the PQCD description based on two-meson distribution
amplitudes~\cite{ChenLi2003ThreeBody}, the high-mass tails
of the $\rho(770)$ and $\omega(782)$ can also contribute
to the $K\bar K$ $P$ wave through the timelike kaon form
factor~\cite{Wang2021VectorKK}.
The spins of the interfering states fix the angular dependence
of each cross term, while their relative phase determines the
sign of its coefficient. In quasi-two-body
approaches based on QCD factorization (QCDF)
\cite{Beneke1999QCDF,KranklMannelVirto2015}, the scalar and
vector kaon form factors carry different strong phases
\cite{Furman2011KKK}. In particular, $\pi\pi\leftrightarrow K\bar K$
rescattering can modify the scalar phase and hence the
$S$--$P$ interference \cite{Furman2005,Boito2017,AlvarezGarrote2023}.
LHCb has mapped the $CP$ asymmetry across the Dalitz plot
\cite{LHCb:2013ptu,LHCb2014,LHCb2023ThreeBodyCP}. In the
lower-mass $K^+K^-$ spectra (Table~\ref{tab:data}), the
hemisphere yield difference changes sign near $1.45\,\GeV$
for $B^+$ and retains the same sign for $B^-$ throughout
the fit window.

$S$--$P$ interference can account for the forward-backward
asymmetry near $1.5\,\GeV$ in
$B^\pm\to K^\pm K^+K^-$ decays~\cite{HuZhang2022KKK}. The decay
$B^\pm\to K^\pm f_2(1270)$~\cite{ChengYang2011Tensor}
followed by $f_2(1270)\to K^+K^-$ also gives rise to a
$D$ wave~\cite{Lesniak2014KKK,Lesniak2024KKK}.
The $S$--$P$ and $P$--$D$ terms are both odd in the
helicity-angle cosine and can cancel in the hemisphere
difference. The $S$--$D$ term integrates to zero in each
hemisphere. To separate the three terms, we build on studies
of partial-wave $CP$ observables
\cite{ZhangGuo2021JHEP,Zhang:2021zhr,Qi2026Norm} and assign
alternating signs to the angular intervals separated by the
zeros of the Legendre polynomial $P_l$ \cite{Qi:2026kws}.
Within the $S/P/D$ truncation, the first- and third-order
asymmetries give independent combinations of $S$--$P$ and
$P$--$D$ interference. The $S$--$D$ term shares its angular
dependence with part of the $P$-wave intensity. We therefore
combine the second- and fourth-order asymmetries with the
$P$-wave fraction to isolate this term.

We fit the two LHCb hemisphere spectra \cite{LHCb2014} jointly
for each charge over $1.10\le\mlow\le1.60\,\GeV$, where
$\mlow$ is the lower of the two $K^+K^-$ invariant masses.
We use the fitted amplitudes to determine how each wave pair
contributes to the angular asymmetries $A_q^{\mathrm{asy},l}$
and their $CP$ counterparts $\ACP^{\mathrm{asy},l}$. Only
the first-order asymmetry follows directly from the published
yields. The higher orders, the $P$-wave fraction, and the three
normalized real interference coefficients are model predictions.
Section~\ref{sec:fit} describes the yield fits and
Sec.~\ref{sec:observables} relates the asymmetries to the
interference coefficients. Section~\ref{sec:results} presents the fit results.
In Sec.~\ref{sec:conclusions} we discuss how the interference
predictions can be tested in angular distributions.

\section{Kinematics and event-yield fit}
\label{sec:fit}
\subsection{Angular convention and partial-wave amplitude}
Of the two oppositely charged kaon pairs, select the pair with
the lower invariant mass $m=\mlow$.
In its rest frame, $\theta_{\mathrm{LHCb}}$ is the angle between
the bachelor kaon and the pair member with the bachelor's charge
\cite{LHCb2014}. We use
\begin{equation}
 x=-\cos\theta_{\mathrm{LHCb}}.
 \label{eq:xdef}
\end{equation}
Thus $x$ uses the oppositely charged pair member. The same
prescription for both charges maps $(m,x)$ to itself under $CP$.
Changing the angular convention reverses odd-order asymmetries.
The full interval $-1\le x\le1$ is kinematically available
throughout the selected mass window.

\begin{table*}[t]
\caption{\label{tab:data}Hemisphere yields used in the fits, based on
Fig.~6 of Ref.~\cite{LHCb2014}. The angular variable is
$x=-\cos\theta_{\mathrm{LHCb}}$. Each mass bin has width
$0.05\,\GeV$. The displayed error convention is $\sqrt N$.}
\centering
\begin{ruledtabular}
\begin{tabular}{lcccc}
$m$ interval (GeV) & $B^+,x>0$ & $B^+,x<0$ & $B^-,x>0$ & $B^-,x<0$\\
\hline
1.100--1.150 & 831 & 1049 & 628 & 517 \\
1.150--1.200 & 906 & 1070 & 579 & 504 \\
1.200--1.250 & 934 & 1099 & 598 & 507 \\
1.250--1.300 & 786 & 958 & 710 & 524 \\
1.300--1.350 & 942 & 1059 & 690 & 668 \\
1.350--1.400 & 1059 & 1222 & 923 & 699 \\
1.400--1.450 & 1275 & 1403 & 1401 & 1006 \\
1.450--1.500 & 1756 & 1362 & 1950 & 990 \\
1.500--1.550 & 1670 & 989 & 1715 & 745 \\
1.550--1.600 & 1245 & 1036 & 1354 & 819 \\
\end{tabular}
\end{ruledtabular}
\end{table*}

At fixed $m$, we expand the amplitude in Legendre polynomials of
$x$. Retaining the $S$, $P$, and $D$ waves of the selected
$K^+K^-$ pair gives, for each charge $q=\pm$,
\begin{equation}
 \mathcal M_q(m,x)=S_q(m)+P_q(m)x+D_q(m)P_2(x),
 \label{eq:amplitude}
\end{equation}
where $P_2(x)=(3x^2-1)/2$. The three complex functions in
Eq.~\eqref{eq:amplitude} are the full amplitudes of the retained
partial waves. The angular kernels below apply to any choice of
their mass dependence within this truncation.

The intensity is proportional to $R(m)|\mathcal M_q(m,x)|^2$,
with common phase-space factor
\begin{equation}
 R(m)=\sqrt{(m^2-4m_K^2)\lambda(m_B^2,m^2,m_K^2)}.
 \label{eq:phase-space}
\end{equation}
Here $\lambda(a,b,c)=a^2+b^2+c^2-2ab-2ac-2bc$, with
$m_K=0.493\,\GeV$ and $m_B=5.279\,\GeV$.

\subsection{Matching theoretical and experimental yields}
For each charge $q=\pm$ we fit the two hemisphere spectra
using the yields in Table~\ref{tab:data}, based on Fig.~6
of Ref.~\cite{LHCb2014}.
The hemisphere index $h$ labels $\Omega_+=(0,1)$ or
$\Omega_-=(-1,0)$ in $x$. Each spectrum has ten bins of width
$\Delta m=0.05\,\GeV$ between $1.10$ and $1.60\,\GeV$.

In this mass interval, the scalar amplitude can receive contributions
from the high-mass tail of the $f_0(980)$ and from the $f_0(1500)$.
An analysis of the same decay proposed the $\rho(1450)$ as a source
of $P$-wave interference with the scalar amplitude near $1.5\,\GeV$
\cite{HuZhang2022KKK}. The $f_2(1270)$ has also been considered
as a $D$-wave contribution in this channel \cite{Lesniak2014KKK}.
For the yield fit we retain these four resonances and allow for a
nonresonant $D$-wave amplitude. The partial waves in
Eq.~\eqref{eq:amplitude} then take the form
\[
\begin{aligned}
 S_q &= a_{f_0(980),q}+a_{f_0(1500),q},\\
 P_q &= a_{\rho(1450),q},\\
 D_q &= a_{f_2(1270),q}+a_{{\rm nr},q}.
\end{aligned}
\]
We write $a_{r,q}(m)=c_{r,q}e^{i\delta_{r,q}}F_r(m)$ and use
the same fixed functions $F_r(m)$ for both charges. For the $f_0(980)$
we use a two-channel Flatt\'e form \cite{Flatte1976,Baru2004} with
$m_\pi=0.13957\,\GeV$ in the $\pi\pi$ phase-space factor. The other
three resonances have constant-width Breit--Wigner line shapes
\cite{BreitWigner1936}. The nonresonant amplitude $a_{{\rm nr},q}$
is constant in $m$ over the fit window. We set
$m_{\rm nr}=m_{f_2(1270)}$ and $\Gamma_{\rm nr}=\Gamma_{f_2(1270)}$ in
its constant line-shape factor $F_{\rm nr}=1/(m_{\rm nr}\Gamma_{\rm nr})$.
Both $D$-wave terms carry the angular factor $P_2(x)$.

In each sample we set $c_{f_0(980),q}=1$ and $\delta_{f_0(980),q}=0$
to define the relative amplitude scale and phase origin. We fit
the magnitudes and phases of the four remaining components
separately for each charge (Table~\ref{tab:parameters}).

We evaluate the predicted yield at the bin centre $m_i$,
\begin{equation}
 N^{\rm th}_{q,h,i}=f_{q,h}(m_i),\qquad
 f_{q,h}(m)\propto R(m)H_{q,h}(m).
 \label{eq:bin-yield}
\end{equation}
The two hemispheres of a given charge share one yield normalization,
which absorbs the common bin width. For each choice of the amplitude
coefficients we determine this scale from the 20 yields of that
charge by weighted least squares with counting weights $1/N_{q,h,i}$.
It cancels in the normalized angular observables and fit fractions.
Integrating $|\mathcal M_q|^2$ over either hemisphere gives
\begin{align}
 H_{q,\pm}&=\int_{\Omega_\pm}\dd x\,|\mathcal M_q(m,x)|^2 \nonumber\\
 &=|S_q|^2+\tfrac13|P_q|^2+\tfrac15|D_q|^2 \nonumber\\
 &\quad\pm\Re\!\left(S_qP_q^*+\tfrac14P_qD_q^*\right).
 \label{eq:hemi}
\end{align}
Thus the hemisphere sum constrains the total intensity and the
difference constrains one linear combination of the real $S$--$P$
and $P$--$D$ interference terms.

For the observed yield $N_{q,h,i}$ we use the bin variance
$V_{q,h,i}=N_{q,h,i}+\sigma_{m;q,h,i}^2$. The second term
accounts for variation of the predicted yield across the bin,
with $\sigma_{m;q,h,i}=|f_{q,h}(m_i+\Delta m/2)
-f_{q,h}(m_i-\Delta m/2)|/2$ at the same normalization.
For each charge sample, the reduced chi-square is
\begin{equation}
 \frac{\chi_q^2}{\nu_q}
 =\frac{1}{\nu_q}\sum_{i=1}^{10}\sum_{h=\pm}
 \frac{(N_{q,h,i}-N^{\rm th}_{q,h,i})^2}{V_{q,h,i}},
 \qquad q=\pm .
 \label{eq:fit-objective}
\end{equation}
Here $\nu_q$ is the nominal number of degrees of freedom for charge
$q$. Each sample supplies 20 yields for the fit of the eight
relative amplitude parameters.

\begin{table*}[t]
\caption{\label{tab:kernels}Independent entries of the real
symmetric kernels in Eq.~\eqref{eq:kernel} for the $S/P/D$
amplitude. The remaining entries follow from
$K_{ji}^{(l)}=K_{ij}^{(l)}$. Numerical entries are rounded.}
\centering
\begin{ruledtabular}
\begin{tabular}{ccccccc}
$l$ & $K_{00}^{(l)}$ & $K_{11}^{(l)}$ & $K_{22}^{(l)}$ & $K_{01}^{(l)}$ & $K_{02}^{(l)}$ & $K_{12}^{(l)}$\\
\hline
0 & $2$ & $2/3$ & $2/5$ & $0$ & $0$ & $0$\\
1 & $0$ & $0$ & $0$ & $1$ & $0$ & $1/4$\\
2 & $-0.309$ & $0.410$ & $0.092$ & $0$ & $0.770$ & $0$\\
3 & $0$ & $0$ & $0$ & $-1/5$ & $0$ & $31/100$\\
4 & $-0.085$ & $-0.132$ & $0.233$ & $0$ & $-0.156$ & $0$\\
\end{tabular}
\end{ruledtabular}
\end{table*}

\section{Angular asymmetries and interference}
\label{sec:observables}
\subsection{Differential and integrated asymmetries}
Following Ref.~\cite{Qi:2026kws}, set $w_l(x)=\sgn[P_l(x)]$.
At fixed mass, define
\begin{equation}
 A_q^{\mathrm{asy},l}(m)=
 \frac{\int_{-1}^{1}\dd x\,w_l(x)|\mathcal M_q(m,x)|^2}
 {\int_{-1}^{1}\dd x\,|\mathcal M_q(m,x)|^2}.
 \label{eq:asy-differential}
\end{equation}
For a mass interval $\mathcal B$, we integrate the numerator
and denominator separately with $R(m)\dd m$ over $\mathcal B$.
The corresponding $CP$ asymmetry is
\begin{equation}
 \ACP^{\mathrm{asy},l}(z)=\tfrac12
 [A_-^{\mathrm{asy},l}(z)-A_+^{\mathrm{asy},l}(z)],
 \label{eq:cp}
\end{equation}
where $z$ denotes $m$ or the same interval $\mathcal B$ for both
charges. At $l=0$, $A_q^{\mathrm{asy},0}=1$ and
$\ACP^{\mathrm{asy},0}=0$, as shown in Fig.~\ref{fig:asymmetries}.

\subsection{Angular kernels and interference}
\label{sec:kernels}
Let $x_1<\cdots<x_l$ be the zeros of $P_l(x)$, with $x_0=-1$
and $x_{l+1}=1$. The weight changes sign at each zero, giving
the real symmetric angular kernel
\begin{equation}
\begin{aligned}
 K^{(l)}_{ij}
 &\equiv\int_{-1}^{1}\dd x\,w_l(x)P_i(x)P_j(x)\\
 &=\sum_{k=0}^{l}(-1)^{l+k}
     \int_{x_k}^{x_{k+1}}\dd x\,P_i(x)P_j(x).
\end{aligned}
\label{eq:kernel}
\end{equation}
Here $i,j=0,1,2$ label the $S$, $P$, and $D$ waves. The
numerator of Eq.~\eqref{eq:asy-differential} is
\begin{equation}
 U_{l,q}=
 \begin{pmatrix}S_q^*&P_q^*&D_q^*\end{pmatrix}
 K^{(l)}
 \begin{pmatrix}S_q\\P_q\\D_q\end{pmatrix}.
 \label{eq:weighted-intensity}
\end{equation}
At $l=0$, $w_0=1$ and orthogonality gives
$K^{(0)}_{ij}=2\delta_{ij}/(2i+1)$. Hence the common denominator is
\begin{equation}
 U_{0,q}=2|S_q|^2+\tfrac23|P_q|^2+\tfrac25|D_q|^2.
 \label{eq:unweighted}
\end{equation}
Thus $A_q^{\mathrm{asy},l}=U_{l,q}/U_{0,q}$. By parity,
$K^{(l)}_{ij}=0$ for odd $l+i+j$ (Table~\ref{tab:kernels}).

\subsubsection{Odd orders: \texorpdfstring{$S$--$P$ and $P$--$D$}{S-P and P-D} interference}
The odd weights select the $S$--$P$ and $P$--$D$ cross terms.
Using the $l=1,3$ entries in Table~\ref{tab:kernels}, we obtain
\begin{align}
 U_{1,q}&=2\Re(S_qP_q^*)+\tfrac12\Re(P_qD_q^*),
 \label{eq:odd1}\\
 U_{3,q}&=-\tfrac25\Re(S_qP_q^*)+\tfrac{31}{50}\Re(P_qD_q^*).
 \label{eq:odd3}
\end{align}
Dividing by $U_{0,q}$ and inverting gives the normalized real
interference coefficients
\begin{equation}
\begin{aligned}
 \mathcal I^{\mathrm R}_{SP,q}\equiv\frac{\Re(S_qP_q^*)}{U_{0,q}}
 &=\frac{31A_q^{\mathrm{asy},1}-25A_q^{\mathrm{asy},3}}{72},\\[2pt]
 \mathcal I^{\mathrm R}_{PD,q}\equiv\frac{\Re(P_qD_q^*)}{U_{0,q}}
 &=\frac{5A_q^{\mathrm{asy},1}+25A_q^{\mathrm{asy},3}}{18}.
\end{aligned}
\label{eq:interference-coefficients}
\end{equation}
Their contributions to $A_q^{\mathrm{asy},1}$ are
$2\mathcal I^{\mathrm R}_{SP,q}$ and $\mathcal I^{\mathrm R}_{PD,q}/2$.

% Place the double-column fit figure and parameter table together at the top of Sec. IV.
\begin{figure*}[t]
\centering
\includegraphics[width=0.465\textwidth]{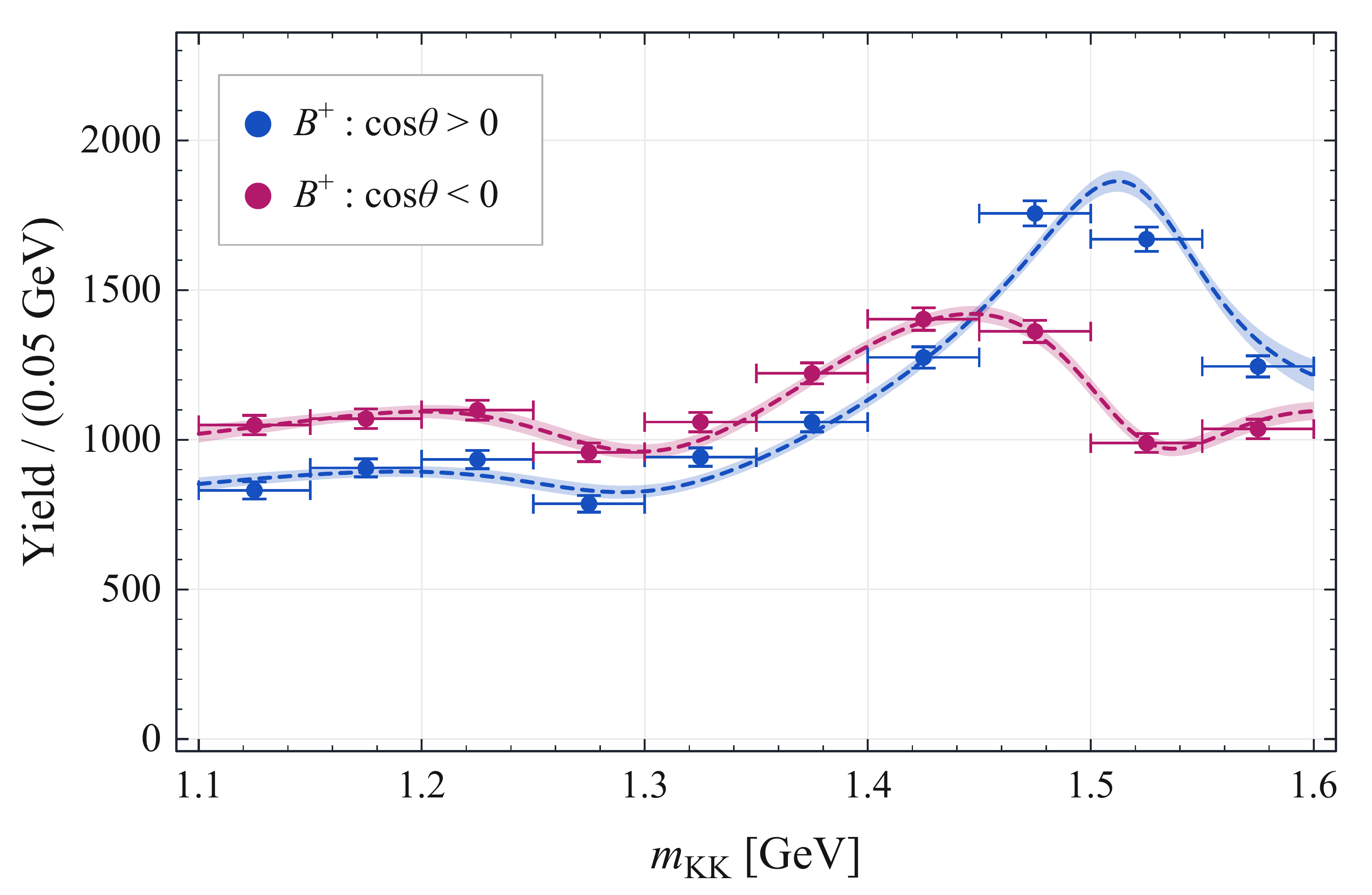}\hfill
\includegraphics[width=0.465\textwidth]{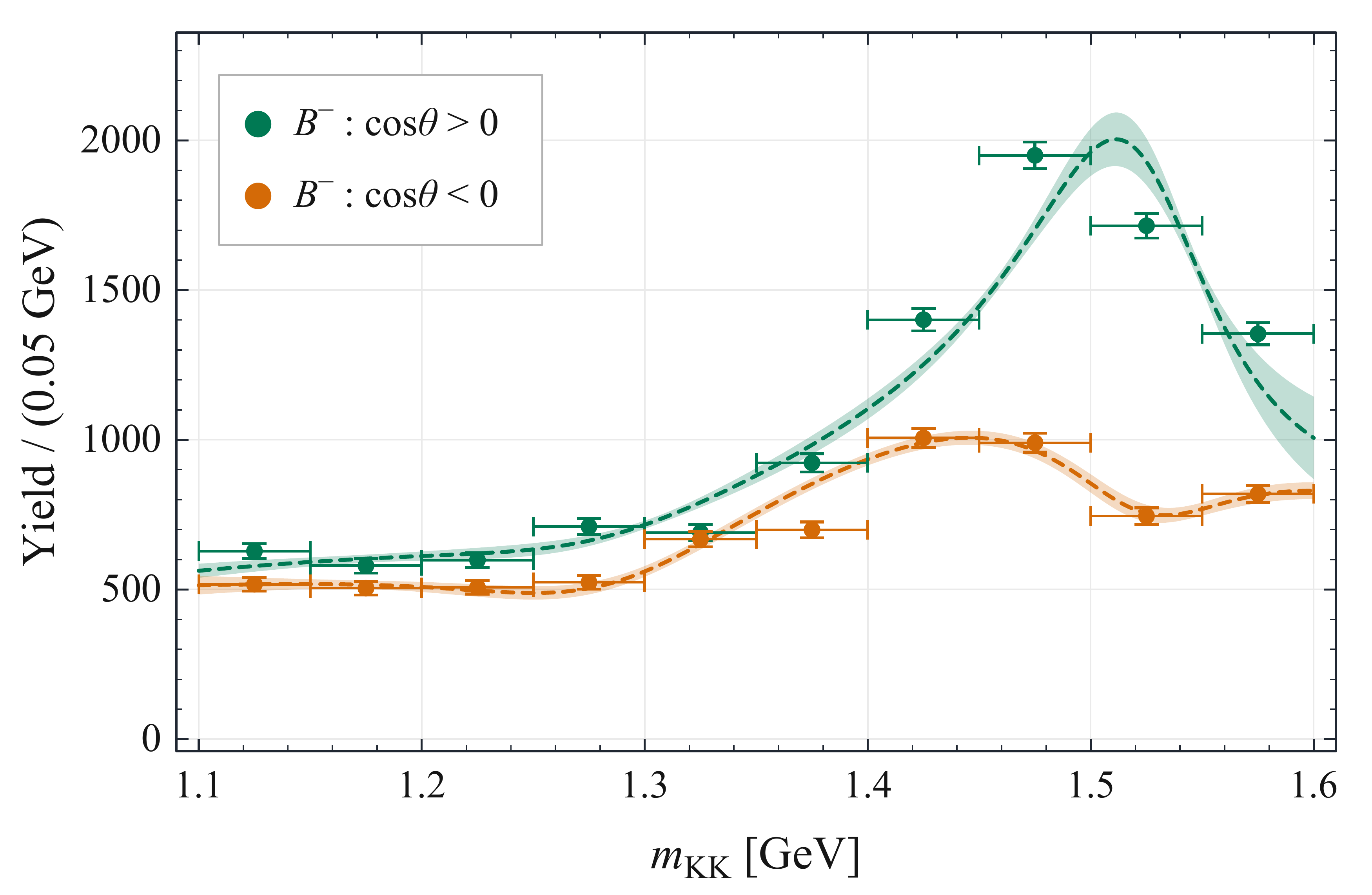}
\caption{\label{fig:yields}Hemisphere yields for $B^+$ (left) and $B^-$ (right).
The points show the yields in Table~\ref{tab:data}.
In Figs.~\ref{fig:yields}--\ref{fig:interference}, $m_{KK}=\mlow$.
Here $\cos\theta=x=-\cos\theta_{\mathrm{LHCb}}$.
Horizontal bars span each $0.05\,\GeV$ bin and vertical bars denote
$\sqrt{N}$. Dashed curves show the fitted mean yields. The shaded
bands give the pointwise $1\sigma$ statistical uncertainties
of the fitted means.}
\end{figure*}

\begin{table*}[t]
\caption{\label{tab:parameters}Relative magnitudes and phases from the
$B^+$ and $B^-$ hemisphere yield fits. For each charge the
$f_0(980)$ amplitude sets the unit magnitude and the phase origin.
Phases are in radians. The quoted uncertainties are local
$1\sigma$ statistical errors. The last row gives the reduced fit statistic
of Eq.~\eqref{eq:fit-objective} for 11 nominal degrees of freedom
per charge.}
\centering
\begin{ruledtabular}
\begin{tabular}{lcccc}
Component & $c_{r,+}$ & $\delta_{r,+}$ & $c_{r,-}$ & $\delta_{r,-}$\\
\hline
$f_0(980)$ & $1$ (fixed) & $0$ (fixed) & $1$ (fixed) & $0$ (fixed) \\
$f_0(1500)$ & $0.179\pm0.017$ & $-2.915\pm0.074$ & $0.316\pm0.038$ & $-2.99\pm0.17$ \\
$\rho(1450)$ & $1.720\pm0.140$ & $2.961\pm0.046$ & $1.960\pm0.340$ & $2.730\pm0.170$ \\
$f_2(1270)$ & $0.350\pm0.045$ & $1.170\pm0.150$ & $0.322\pm0.073$ & $1.990\pm0.430$ \\
$D_{\mathrm{nr}}$ & $0.872\pm0.077$ & $-2.741\pm0.088$ & $0.950\pm0.170$ & $-2.73\pm0.370$ \\
\hline
$\chi_q^2/\nu_q$ & \multicolumn{2}{c}{$0.989$}
 & \multicolumn{2}{c}{$1.237$}\\
\end{tabular}
\end{ruledtabular}
\end{table*}

\subsubsection{Even orders: \texorpdfstring{$S$--$D$}{S-D} interference}
\label{sec:sd}
The even weights retain $S$--$D$ interference and all three
diagonal intensities,
\begin{align}
 U_{l,q}={}&K_{00}^{(l)}|S_q|^2+K_{11}^{(l)}|P_q|^2
                  +K_{22}^{(l)}|D_q|^2 \nonumber\\
 &+2K_{02}^{(l)}\Re(S_qD_q^*),\qquad l=2,4.
 \label{eq:even-direct}
\end{align}
Since $x^2=[1+2P_2(x)]/3$, the $P$-wave intensity and
$S$--$D$ interference both contribute to the coefficient of
$P_2(x)$. Eliminating $|S_q|^2$ with Eq.~\eqref{eq:unweighted}
and using $3K_{11}^{(l)}=K_{00}^{(l)}+2K_{02}^{(l)}$ gives
\begin{equation}
\begin{aligned}
 A_q^{\mathrm{asy},l}-\tfrac12K_{00}^{(l)}
 &=2K_{02}^{(l)}X_q
 +\tfrac{5K_{22}^{(l)}-K_{00}^{(l)}}{2}\FF^{(0)}_{D,q},\\
 X_q&\equiv\frac{\Re(S_qD_q^*)+|P_q|^2/3}{U_{0,q}} .
\end{aligned}
\label{eq:even-reduced}
\end{equation}
We define the zeroth-order $P$- and $D$-wave fit fractions by
\begin{align}
 \FF^{(0)}_{P,q}
 &\equiv\frac{\int_{-1}^{1}\dd x\,|P_q x|^2}{U_{0,q}}
 =\frac{2|P_q|^2}{3U_{0,q}},\label{eq:ff-p}\\
 \FF^{(0)}_{D,q}
 &\equiv\frac{\int_{-1}^{1}\dd x\,|D_q P_2(x)|^2}{U_{0,q}}
 =\frac{2|D_q|^2}{5U_{0,q}}.\label{eq:ff-d}
\end{align}
For $l=2,4$, Eq.~\eqref{eq:even-reduced} gives two independent
constraints that fix $X_q$ and $\FF^{(0)}_{D,q}$. To isolate
$S$--$D$ interference we also need the $P$-wave fraction,
which we take from the fit. We then obtain
\begin{equation}
 \mathcal I^{\mathrm R}_{SD,q}
 \equiv\frac{\Re(S_qD_q^*)}{U_{0,q}}
 =X_q-\tfrac12\FF^{(0)}_{P,q}.
 \label{eq:sd-interference}
\end{equation}
Equations~\eqref{eq:interference-coefficients} and
\eqref{eq:sd-interference} refer to coherent partial waves.
For example, the angular weights select the sum of all four
$S$--$D$ products formed by the two scalar and two $D$-wave
amplitudes. They cannot separate these products individually.
For a mass interval, we integrate each numerator and $U_{0,q}$
separately with $R(m)\dd m$ before taking the ratio.

\begin{figure*}[t]
 \centering
 \begin{minipage}[t]{0.422\textwidth}
  \centering
  \includegraphics[width=\linewidth]{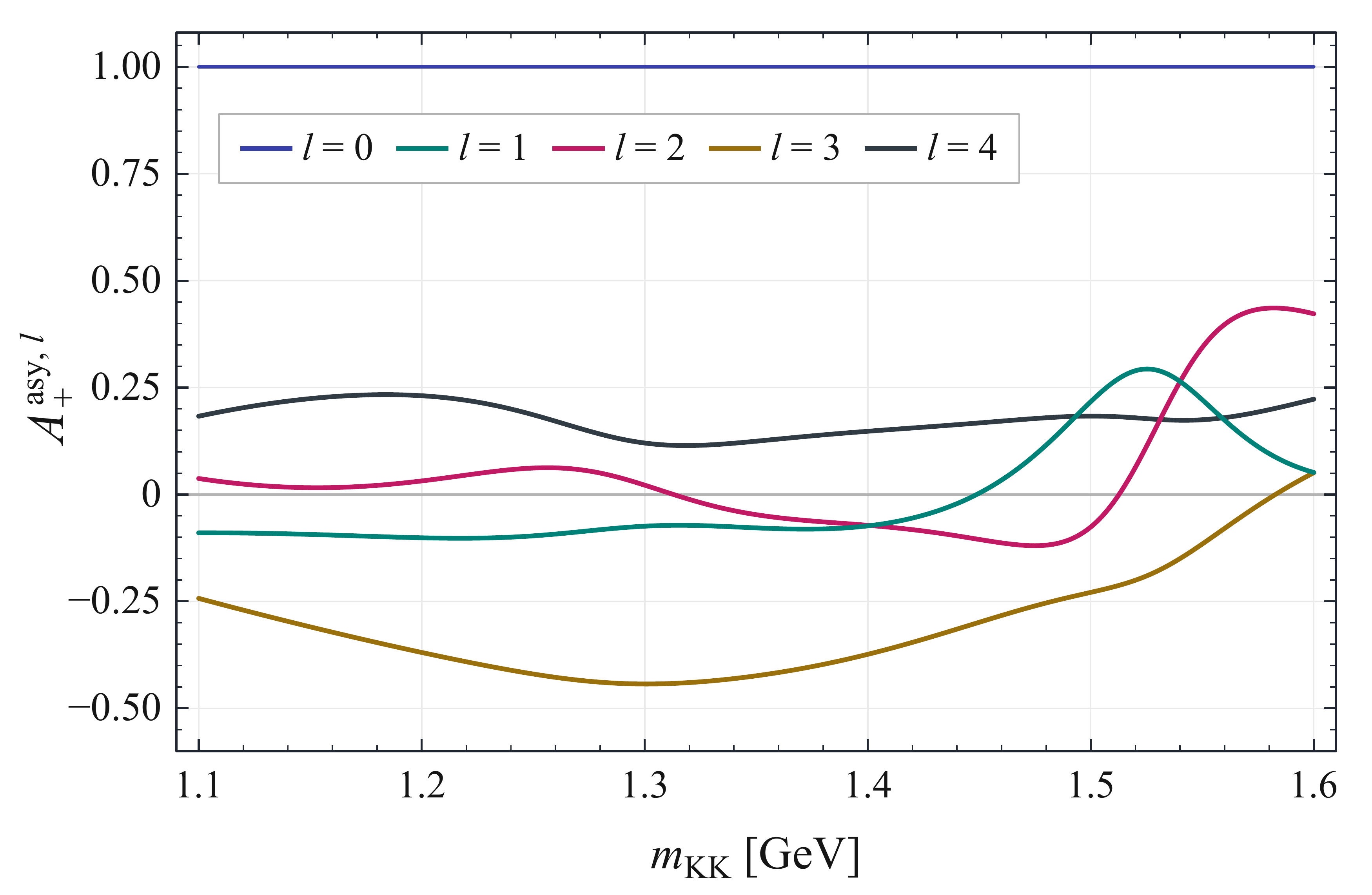}\\
  (a)
 \end{minipage}\hspace{0.035\textwidth}%
 \begin{minipage}[t]{0.422\textwidth}
  \centering
  \includegraphics[width=\linewidth]{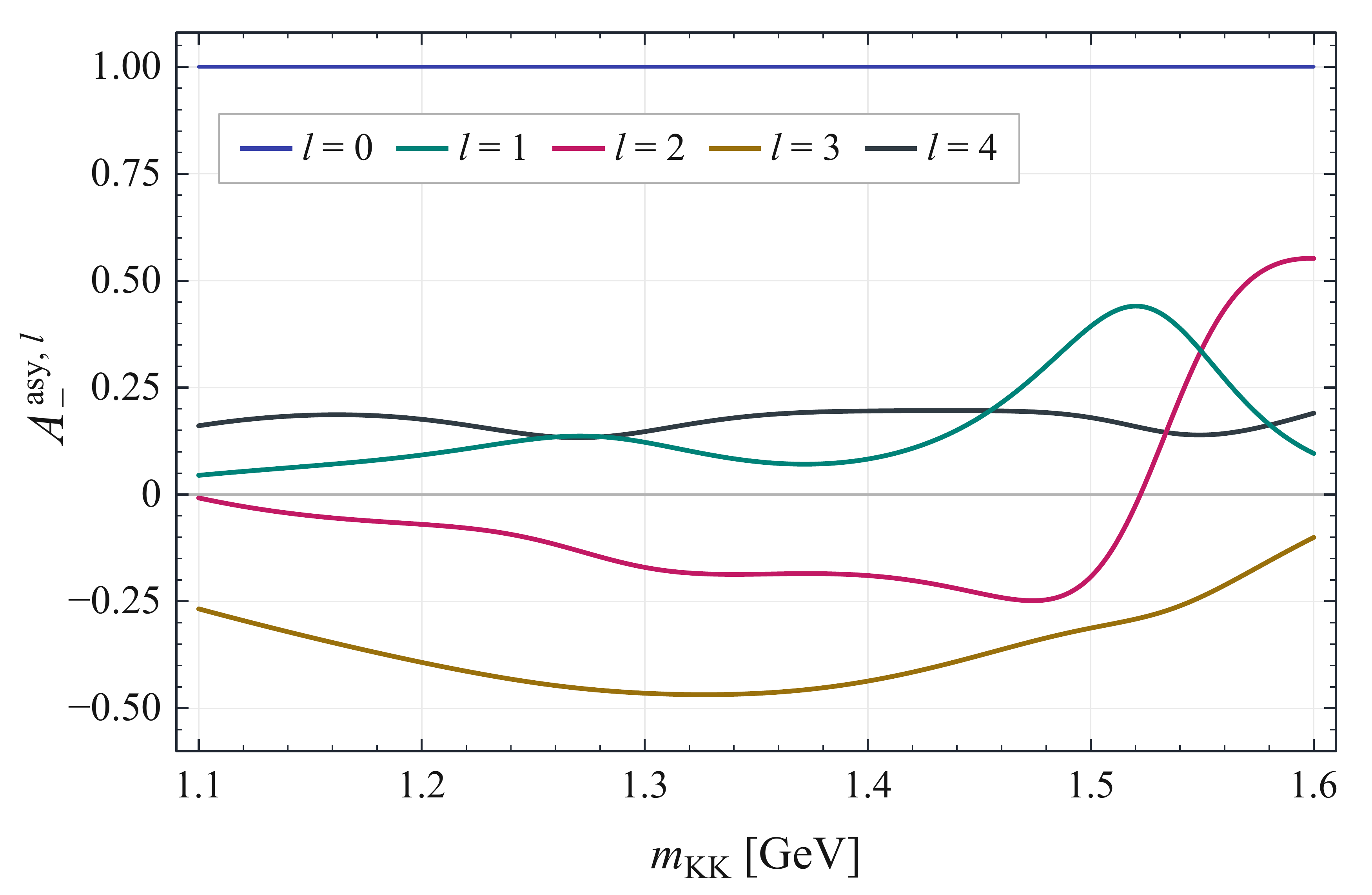}\\
  (b)
 \end{minipage}\par\smallskip
 \begin{minipage}[t]{0.422\textwidth}
  \centering
  \includegraphics[width=\linewidth]{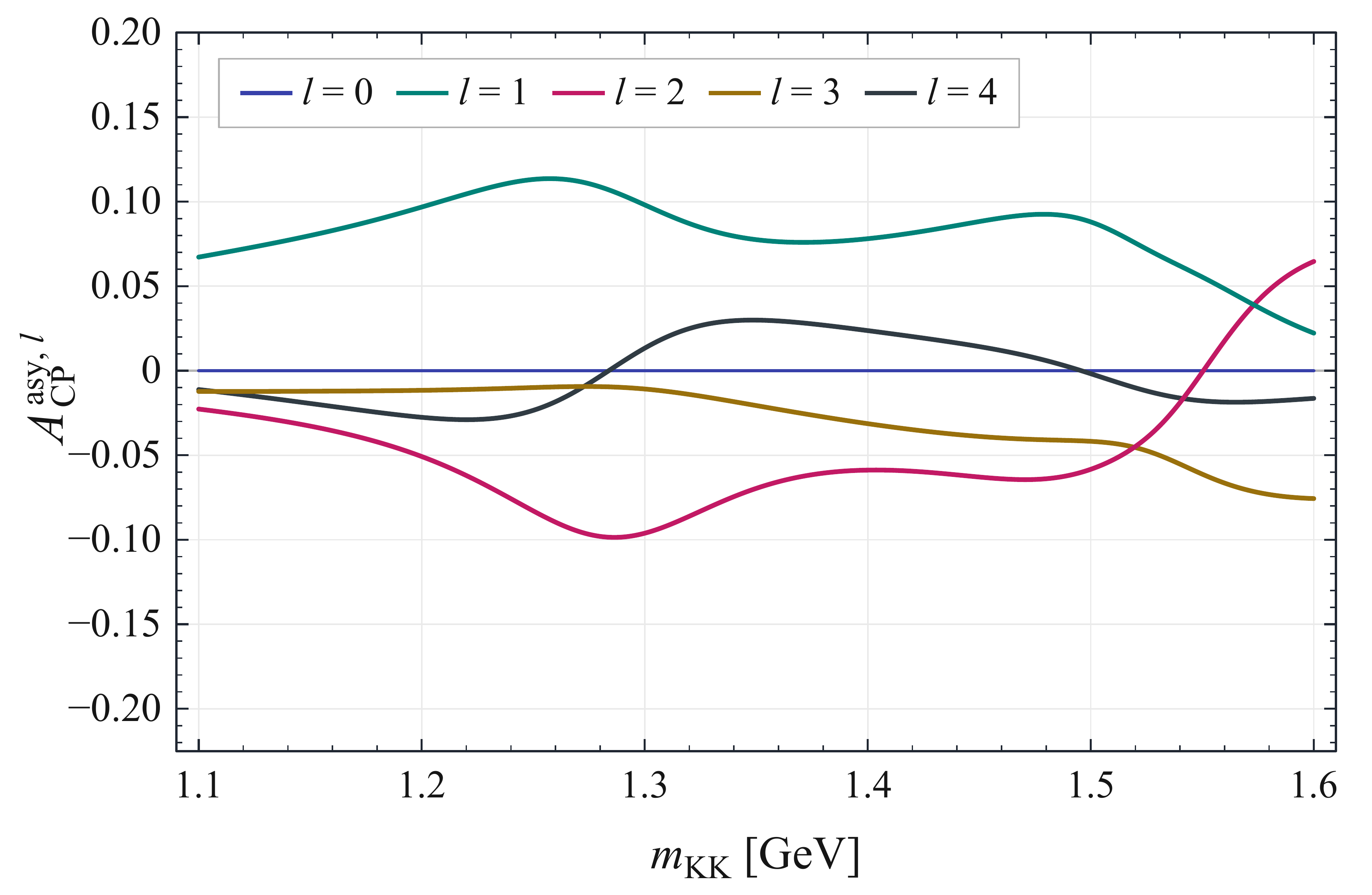}\\
  (c) 
 \end{minipage}
 \caption{\label{fig:asymmetries}Differential asymmetries for (a) $B^+$ and
 (b) $B^-$, and (c) their $CP$ half-difference as defined in
 Eq.~\eqref{eq:cp}. The curves show the central predictions of the fit.
 At $l=0$ the charge-specific asymmetries equal unity and their
 $CP$ half-difference vanishes.}
\end{figure*}

\begin{table*}[t]
\caption{\label{tab:integrated}Asymmetries (\%) integrated over $1.10\le m\le1.60\,\GeV$ with
weight $R(m)$. The last two columns give contributions to the $CP$
asymmetry in percentage points. Interference is from $S$--$P$ and
$P$--$D$ at $l=1,3$ and from $S$--$D$ at $l=2,4$.}
\centering
\begin{ruledtabular}
\begin{tabular}{crrrrr}
$l$ & $A_+^{\mathrm{asy},l}$ & $A_-^{\mathrm{asy},l}$ &
$\ACP^{\mathrm{asy},l}$ & Diagonal & Interference\\
\hline
1 & $+0.83$ & $+18.61$ & $+8.89$ & $+0.00$ & $+8.89$ \\
2 & $+3.82$ & $-5.58$ & $-4.70$ & $-1.20$ & $-3.50$ \\
3 & $-29.83$ & $-35.53$ & $-2.85$ & $+0.00$ & $-2.85$ \\
4 & $+17.61$ & $+17.35$ & $-0.13$ & $-0.84$ & $+0.71$ \\
\end{tabular}
\end{ruledtabular}
\end{table*}

\begin{table*}[!t]
\caption{\label{tab:interference}Normalized real interference coefficients
integrated over $1.10\le m\le1.60\,\GeV$.
Differences are $B^-$ minus $B^+$.}
\centering
\begin{ruledtabular}
\begin{tabular}{lrrr}
Wave pair & $B^+$ & $B^-$ & Charge difference\\
\hline
$S$--$P$ & $+0.1071$ & $+0.2035$ & $+0.0964$ \\
$P$--$D$ & $-0.4120$ & $-0.4417$ & $-0.0297$ \\
$S$--$D$ & $-0.1552$ & $-0.2007$ & $-0.0454$ \\
\end{tabular}
\end{ruledtabular}
\end{table*}

\begin{figure*}[!t]
 \centering
 \begin{minipage}[t]{0.465\textwidth}
  \centering
  \includegraphics[width=\linewidth]{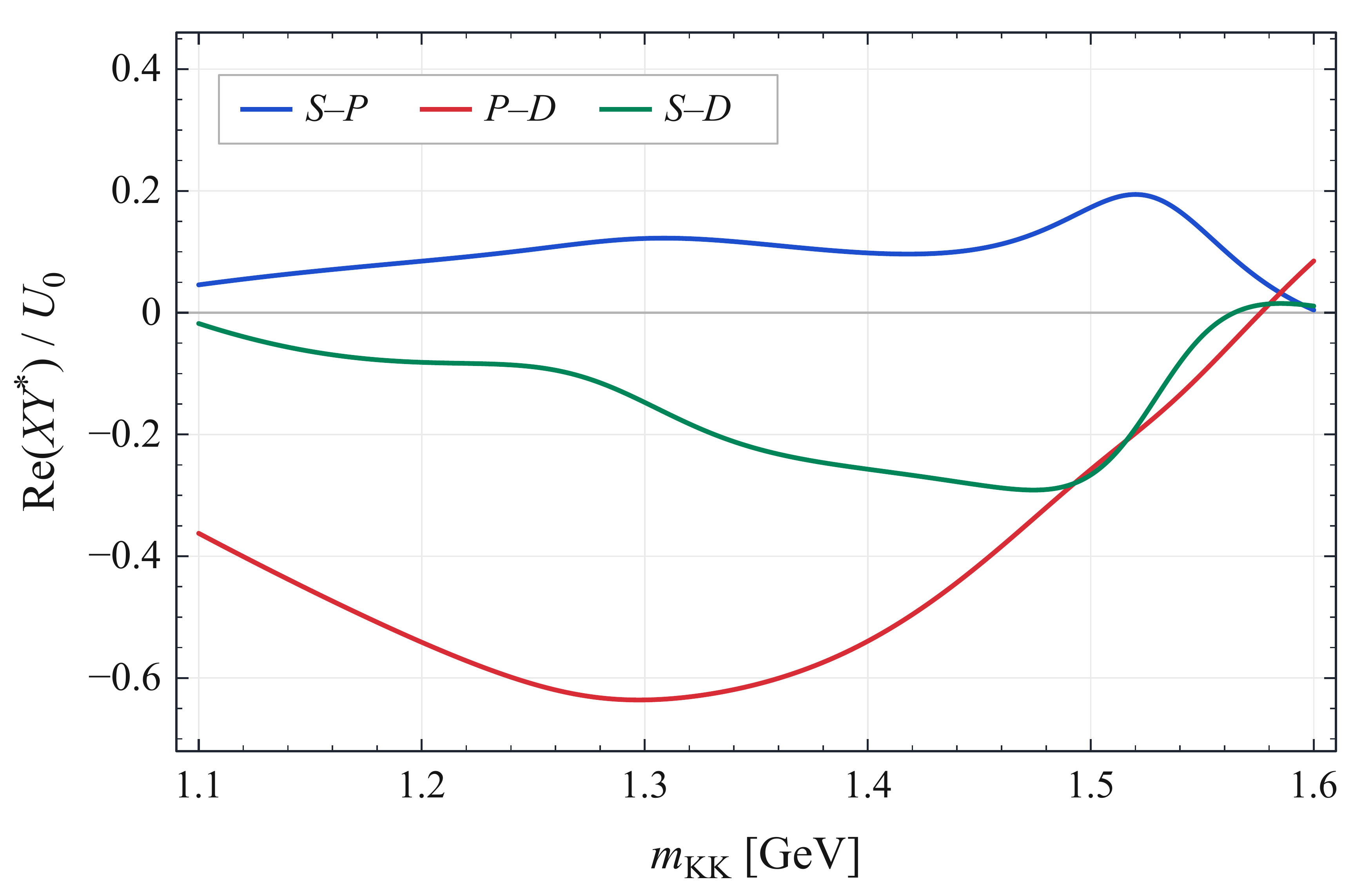}\\

 \end{minipage}\hfill
 \begin{minipage}[t]{0.465\textwidth}
  \centering
  \includegraphics[width=\linewidth]{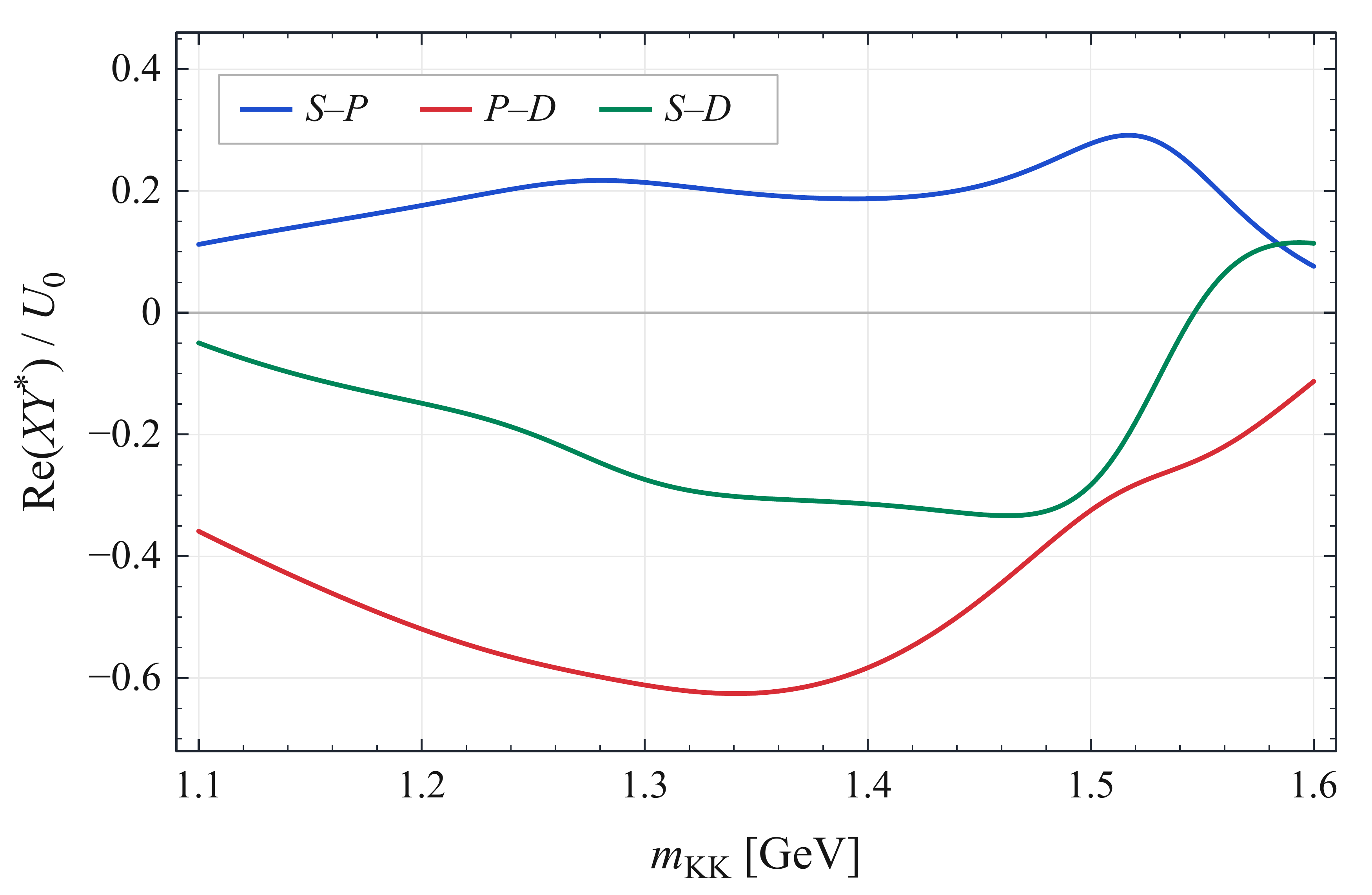}\\
 
 \end{minipage}
 \caption{\label{fig:interference}Normalized real interference coefficients
 $\mathcal I^{\mathrm R}_{XY,q}=\Re(X_qY_q^*)/U_{0,q}$
 for $B^+$ (left) and $B^-$ (right). The blue, red, and green curves
 correspond to $XY=SP$, $PD$, and $SD$, respectively.
 The curves show the central predictions of the fit.}
\end{figure*}

\section{Results}
\label{sec:results}
Fitting the hemisphere yields in Table~\ref{tab:data} with
Eqs.~\eqref{eq:bin-yield}--\eqref{eq:fit-objective} gives
$\chi_+^2/\nu_+=0.989$ and $\chi_-^2/\nu_-=1.237$.
Figure~\ref{fig:yields} shows the fits and Table~\ref{tab:parameters}
lists the amplitude parameters.Figure~\ref{fig:asymmetries} shows the central predictions from
Eqs.~\eqref{eq:amplitude}, \eqref{eq:asy-differential}, and
\eqref{eq:cp}. The first-order asymmetry changes sign near
$1.45\,\GeV$ for $B^+$ and remains positive for $B^-$.
Integrating the weighted and unweighted intensities separately
with $R(m)\dd m$ gives the $CP$ asymmetries in
Table~\ref{tab:integrated}. In order of increasing $l$ from
1 to 4, they are $+8.89\%$, $-4.70\%$, $-2.85\%$, and $-0.13\%$.

Equation~\eqref{eq:interference-coefficients} gives the blue and
red curves in Fig.~\ref{fig:interference} and the integrated
coefficients in Table~\ref{tab:interference}. For $B^+$,
$S$--$P$ and $P$--$D$ interference contribute $+21.43$ and
$-20.60$ percentage points to $A_+^{\mathrm{asy},1}$
[Eq.~\eqref{eq:odd1}]. Both contributions are negative at
third order [Eq.~\eqref{eq:odd3}]. 
For $B^-$, the corresponding first-order contributions are
$+40.70$ and $-22.09$ percentage points. Taking the half-difference
between charges gives an $S$--$P$ contribution of $+9.637$
percentage points and a $P$--$D$ contribution of $-0.744$
percentage points to $\ACP^{\mathrm{asy},1}$. The $S$--$P$
term thus accounts for most of the first-order $CP$ asymmetry.

At even orders we solve Eq.~\eqref{eq:even-reduced} for
$X_q$ and $\FF^{(0)}_{D,q}$. The integrated values are
$X_+=+0.0338$ and $X_-=-0.0196$. The $P$-wave fractions from
Eq.~\eqref{eq:ff-p} are $37.80\%$ and $36.22\%$, respectively.
Subtracting half of each fraction as in
Eq.~\eqref{eq:sd-interference} gives
$\mathcal I^{\mathrm R}_{SD,+}=-0.1552$ and
$\mathcal I^{\mathrm R}_{SD,-}=-0.2007$.
The $S$--$D$ term contributes $-3.50$ percentage points to the
second-order $CP$ asymmetry. At fourth order its contribution
of $+0.71$ percentage points nearly cancels the diagonal
contribution of $-0.84$ percentage points.

\section{Discussion and conclusions}
\label{sec:conclusions}
Which partial waves interfere to produce a local $CP$ asymmetry
in a three-body decay? At fixed two-body invariant mass,
integration over the full
helicity-angle range with unit weight removes interference
between distinct partial waves by orthogonality. The difference
between the two hemisphere yields retains the odd interference
terms. Yet a small difference can conceal large $S$--$P$ and
$P$--$D$ contributions of opposite sign. The $S$--$D$ term
integrates to zero in each hemisphere, irrespective of its size.

By assigning alternating signs to the angular intervals bounded
by the zeros of $P_l(x)$, we obtain a different combination of
partial waves at each order. Within the $S/P/D$ truncation,
the first and third orders suffice to separate the normalized
real $S$--$P$ and $P$--$D$ interference coefficients
[Eq.~\eqref{eq:interference-coefficients}].
Isolating $S$--$D$ interference requires one more input.
The $P$-wave intensity and $S$--$D$ interference both contribute to the
coefficient of $P_2(x)$. The second and fourth orders determine
$X_q$ and the $D$-wave fraction. Subtracting half the $P$-wave
fraction from $X_q$ isolates $\mathcal I^{\mathrm R}_{SD,q}$.
Their charge differences give each wave pair's contribution
to the angular $CP$ asymmetries.

In $B^\pm\to K^\pm K^+K^-$ the third order provides a test
of the cancellation in the first. If
$\mathcal I^{\mathrm R}_{PD,q}=0$, Eq.~\eqref{eq:interference-coefficients}
requires $A_q^{\mathrm{asy},3}=-A_q^{\mathrm{asy},1}/5$.
Over $1.10\le\mlow\le1.60\,\GeV$, the fit gives
$A_+^{\mathrm{asy},1}=+0.83\%$ and
$A_+^{\mathrm{asy},3}=-29.83\%$. The first value alone would imply
$-0.17\%$ at third order if the $P$--$D$ term vanished.
Only the first order is directly accessible from the published
hemisphere yields. All three interference coefficients depend
on the amplitude model.

Splitting each hemisphere at $|x|=\sqrt{3/5}$ would allow
experiments to measure the first and third orders together
and test the predicted cancellation. Yields in the intervals defined by
the zeros of $P_2$ and $P_4$, together with an independent
$P$-wave fraction in the same mass bin, would also test the
$S$--$D$ prediction. For a given weight, the angular kernels
are independent of the resonance line shapes. The same analysis
therefore applies to other decays of a spinless meson into
three pseudoscalars, such as $B^\pm\to K^\pm\pi^+\pi^-$,
in regions with full angular coverage and negligible higher
partial waves.

\begin{acknowledgments}
This work was supported by the National Natural Science Foundation
of China under Grant Nos.~12405115,  12275024 and 12475096,
and by the High-Level Scientific Research Fund of Ningbo University
under Grant No.~GJPY2026032.
\end{acknowledgments}

\clearpage
\bibliographystyle{apsrev4-2}
\bibliography{refs1}
\end{document}